\documentclass{aastex701}
\usepackage{multirow}
\shorttitle{New optical list of magnetically sensitive lines}

\begin{document}

\title{New optical list of magnetically sensitive atomic lines \\ based on spot and photosphere spectra of the Sun}

\author[0000-0003-1916-9976]{Pakakaew Rittipruk}
\affiliation{National Astronomical Research Institute of Thailand, Chiang Mai 50180, Thailand}
\email{pakakaew@narit.or.th}

\author[0000-0003-0433-3665]{Hugh R. A. Jones}
\affiliation{Centre for Astrophysics Research, University of Hertfordshire, College Lane, Hatfield AL10 9AB, UK}
\email{h.r.a.jones@herts.ac.uk}

\author[0000-0002-3392-6956]{Sirinrat Sithajan}
\affiliation{National Astronomical Research Institute of Thailand, Chiang Mai 50180, Thailand}
\email{sirinrat@narit.or.th}

\author[0000-0003-0757-6689]{William Martin}
\affiliation{Centre for Astrophysics Research, University of Hertfordshire, College Lane, Hatfield AL10 9AB, UK}
\email{w.e.martin@herts.ac.uk}

\author[0000-0002-3683-1952]{Ronny Errmann}
\affiliation{Centre for Astrophysics Research, University of Hertfordshire, College Lane, Hatfield AL10 9AB, UK}
\email{ronny.errmann@gmail.com}

\author[0009-0001-1013-4972]{Yuri Lyubchik}
\affiliation{Main Astronomical Observatory, National Academy of Sciences of Ukraine, 27 Akademika Zabolotnoho St, 03143 Kyiv, Ukraine}
\email{lyu@mao.kiev.ua}

\begin{abstract}

Stellar noise driven by magnetic activity is a major challenge in detecting Earth-like exoplanets using the radial velocity technique and for precise determination of stellar abundances. The impact of magnetic activity on spectral line profiles, as well as the extent to which individual lines are affected, depends on their magnetic sensitivity. In this study, we analyze high-resolution spectra of the solar photosphere and sunspots, which probe a range of magnetic field strengths, to identify magnetically sensitive absorption lines and construct an empirical line list. These spectra were obtained using the EXOplanet High-resolution SPECtrograph instrument at the University of Hertfordshire and are complemented by photospheric and umbral atlases from the National Solar Observatory archive, acquired with the Fourier Transform Spectrometer at the McMath-Pierce Solar Telescope. Based on magnetic-sensitive and activity indicator absorption lines reported in the literature, we quantify the line shape perturbation to define a magnetic sensitive as Zeeman-sensitivity index. This is complemented by a temperature-sensitivity index, providing a proxy for assessing line reliability. In addition, we flag lines with significant Stokes $V$ and those affected by blending. Our final catalogue comprises 1542 lines detected in the wavelength range of 3950 to 6670\;\AA.
\end{abstract}



\section{Introduction} \label{sec:intro}

The discovery of exoplanets using high-resolution spectrographs has led to their deployment on most large ground-based observatories over the last few decades. Aside from exoplanets, these spectrographs can provide high-precision abundances of thousands of lines, which can be key for a variety of studies, e.g., the differential abundance of Sun-like stars \citep{2009ApJ...704L..66M, 2014ApJ...791...14M, 2014A&A...572A..48R, 2018ApJ...865...68B}. Although astronomical instrumentation has advanced significantly, stellar noise remains a fundamental constraint that limits overall performance on precision and detection capability. 

The stellar noise arises from stellar activity and can mimic or obscure the subtle wavelength shifts associated with the Doppler effect, increasing the uncertainty in locating the true center of absorption lines. It also distorts the line's profiles by altering their depth, width, and symmetry, which further complicates the fitting procedures used to extract profile information. For the determination of the radial velocity (RV) in exoplanet detection, the high-resolution spectroscopy instrument, ESPRESSO, achieves a precision of 50 cm s$^{-1}$, which is above the expected 10 cm s $^{-1}$ due to the impact of stellar noise \citep{Pepe2014, Pepe2021}. For chemical abundance estimation, stellar surface activities perturb the spectral profile and give rise to a variety of signals. For example, \cite{Nordlander2024MNRAS.535.2863} investigated the effect of magnetic perturbation on the determination of stellar parameters and found that chromospheric activity could induce an underestimation of metallicity ([Fe/H]) of 0.06 to 0.2 dex for the active star with activity index (log $R'_{\rm HK}$) between -4.3 and -4.0, while the microturbulence velocity ($v_{\rm micro}$) is overestimated in the range of 0.2 to 0.7 km $\rm s^{-1}$.

This stellar noise is induced by the stellar activities on their surface and has a wide range of causes, including temperature, rotation, macro- and micro-turbulence, and magnetic field. \citep{Meunier2010, Dumusque2011a, Dumusque2011b, Dumusque2015, Dumusque2016, 2023MNRAS.525.3344D, 2023AJ....165...98L}. Temperature variation affects thermal broadening, line strength, and the presence of absorption features, while rotation and turbulence induce profile broadening. Sunspots that arise from the variation of the magnetic field related to the activity level of the star could induce radial velocity signals similar to the signature of exoplanets \citep{Hatzes2002, Lagrange2010}. These provide a ready reason for preferring long-term measurements of relatively quiet stars. The study of \cite{Vieytes2025} on the influence of chromospheric activity on line formation also shows that magnetic activity affects the spectral line profiles based on the integral flux variation using the stellar modeling technique. \cite{2018AJ....156..180W} introduce a set of activity indicator lines other than the chromatic \ion{Ca}{2} H \& K line using the line core flux variation. However, even quiet stars are subject to considerable fluctuations in their activity cycles \citep{2022AJ....164...84A}, including grand minima \citep{2024arXiv240210911V} akin to the Maunder minimum in the Sun.

One particular useful diagnostic of stellar magnetic on the spectral line profiles is the Zeeman effect (e.g.,\cite{Solana2005}). In the presence of a magnetic field, atomic absorption lines split into several components due to the interaction between the atomic magnetic moments and the external field. The magnitude and pattern of this splitting vary from line to line, depending on the atomic properties of the transition. A parameter related to the line response to the magnetic field of the stars is the Land\'e $g$-factor \citep{Stenflo1973, 1982SoPh...77..285L}. This atomic g-factor is routinely calculated and provided for atomic line lists used in astronomy. 

Although Zeeman splitting provides a characteristic pattern, how it actually presents depends on the polarization and magnetic field relative to the observer. This can be expected to vary in time and across the surface of the star (e.g., \cite{1982PASP...94..989M}). The utility of Zeeman splitting has been widely appreciated to provide fluctuations in photospheric spectral line strengths, shapes, and shifts \citep{1997ApJ...485..319S} and in particular the potential diagnostic value of unsigned magnetic flux ($\Delta\alpha B^2$) in line formation. In particular, \citet{2023MNRAS.522.5862L} successfully modeled this unsigned magnetic flux in HARPS-N spectra of the Sun and found a robust correlation with contemporaneous values measured by the Solar Dynamics Observatory. 

In this paper our focus is on finding the magnetically sensitive lines in different high-resolution spectral data of the Sun and sunspot. In Section~\ref{sec:observation}, we present the observational material used. In Section~\ref{sec:methodology}, our methodology based on magnetic-sensitive and activity-sensitive lines identified in the literature is developed, and Sections~\ref{sec:result} discuss the production of our line list, the atomic line identifications, and the uncertainties associated with our values. Finally, the results obtained are discussed and summarized in Section ~\ref{sec:discussion}

\section{Observational data of the Sun} \label{sec:observation}

    \subsection{EXOhSPEC at University of Hertfordshire data\label{ssec:exohspec}}
\begin{figure*}
        \centering
        \includegraphics[width=0.90\textwidth]{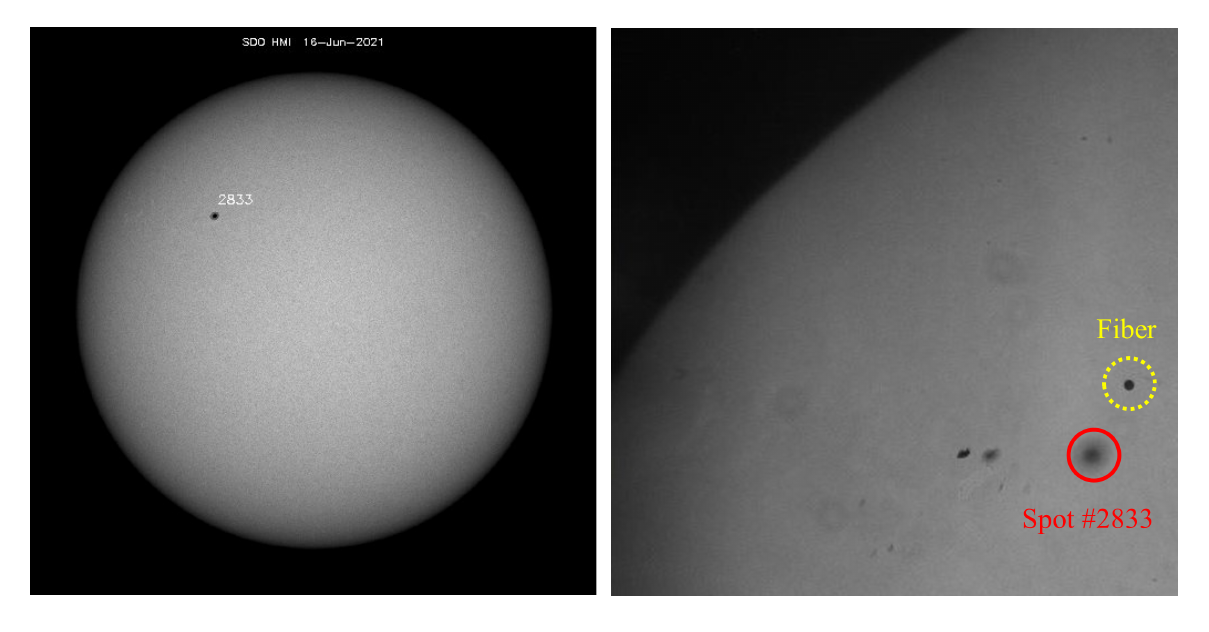}
        \caption{
        Left panel: Sun image from the SOHO observatory during the time of observation. Right panel: The image from the guiding camera of the EXOhSPEC fiber injection unit shows the EXOhSPEC 62.5 \micron\ fiber core appeared as black dot inside yellow dashed circle and the sunspot region \#2833 marked with red solid circle. The fiber core size is relatively smaller compared to spot size, allowing it to positioned at the darkest region.
        \label{fig:spot_uh}}
    \end{figure*}

    The spatially resolved spectra of the magnetically active region (sunspot) and the relatively inactive region (photosphere) were obtained simultaneously using the EXOplanet High-resolution SPECtrograph (EXOhSPEC) spectrograph attached to a 0.2m Celestron telescope.  In Figure~\ref{fig:spot_uh}, the left panel displays the Sun image with the sunspot identification as \#2833 from the SOHO observatory with the corresponding observation date and time, while the right panel shows the Sun image from EXOhSPEC from the guiding camera connected to the injection unit with the sunspot \#2833 (inside the solid red circle) during the observation. The optical fiber connected to the injection unit has a core diameter of 62.5 \micron\ and appears as a black dot in the guiding camera (inside the yellow dashed circle) which is smaller than the sunspot.  
    
    The observation was carried out on June 16, 2021, at the University of Hertfordshire, Hatfield, UK. The instrumental setup is described in \cite{2021PASP..133b5001J} and the spectra were observed with an exposure time of 30 seconds, allowing the tracking system to maintain the fiber position for each exposure. We note that there was no control or consideration of the polarization effects that might impact the optics, and particularly the fibers. The obtained spectrum achieved a resolving power of $\sim$70,000 with a wavelength coverage of 3940 to 7940\;\AA. The reduction EXOhSPEC spectra were processed using HiFLex Pipeline (see \cite{2020PASP..132f4504E}), where the raw data were bias subtraction, aperture tracing, wavelength calibration and normalization. 
    
    To increase the signal-to-noise ratio (SNR) and to remove the 5-minute time scale of the p-mode oscillation period of the Sun, we combined the individual spectrum. To investigate the effect of magnetic field on the spectral profile including the difference field condition, we combined the extracted spectra based on the magnetic activity indication feature; \ion{Ca}{2} H emission, which were categorized into three different datasets. We first selected five spectra with the fiber core plausibly centered on the sunspot's dark region, as indicated by the stronger \ion{Ca}{2} H emission line, hereafter EXOhS05. Second, 25 consecutive spot-region spectra were selected to access a higher-SNR comparison spectrum, hereafter EXOhS25. These spectra exhibit \ion{Ca}{2} H emission and are expected to sample both umbral and penumbral components. Third, a set of 30 non-spot spectra from a quiet Sun (photosphere) region obtained in the sunspot neighborhood, with no evidence of emission feature of \ion{Ca}{2} H line, hereafter EXOhPhot. Given the spatial coincidence of our datasets, the limb darkening effect \citep{2024ApJ...973...11P} is not expected to be significant. Consistently, no distinguishable differences are found when we inter-compare the data between our different photosphere regions around the spot, and we cannot perceive any difference, indicating that limb-darkening effect is negligible.

    \subsection{FTS McMath-Pierce Solar Telescope at Kitt-Peak National Observatory\label{ssec:ftsmcmath}}
    To account for temporal variability and enable cross-validation, we adopted the solar photosphere and sunspot atlases. These datasets provide a higher resolution power of R$\approx$480,000 and a signal-to-noise ratio relative to the EXOhSPEC data, and are corrected for telluric lines, making them suitable as reference benchmarks. We obtain the NSO Solar spectral atlases from the National Solar Observatory (NSO) data archive. The spectra were observed with the Fourier Transform Spectrometer (FTS) attached to the McMath-Pierce Solar Telescope at the Kitt-Peak National Observatory (KPNO). The photosphere data (hereafter, FTS Phot) were recorded between February 23 and October 18, 1983, \citep{1998assp.book.....W}\footnote{https://nispdata.nso.edu/ftp/pub/atlas/visatl/} while the umbral data (hereafter, FTS Spot) were observed between March 24, 1981 and June 16, 1983, \citep{2000asus.book.....W, 2005asus.book.....W}\footnote{https://nispdata.nso.edu/ftp/pub/atlas/spot4atl/}. The observation logs for the Sun's photosphere and sunspot are shown in Table~\ref{tab:ftslog}.

    The FTS McMath-Pierce observations (FTS McMath) of the photosphere were taken separately at three epochs, while the umbral spectra were taken at four different epochs (see Table~\ref{tab:ftslog} and no specific details of the observations are provided \citep{2000asus.book.....W, 2005asus.book.....W}. The discontinuity in the observation should not be a significant factor in our analysis because the photosphere and sunspot spectra are localized. The average magnetic field strength of the sunspot used to acquire the umbral spectrum is typically 100 times higher than that of the photospheric (as quiet sun) spectrum, enough to induce the Zeeman broadening effect.

    \subsection{The atlases of Stokes \texorpdfstring{$V$}{} spectra from FTS polarimeter at the Kitt Peak observatory\label{ssec:stoks}} 

    The influence of magnetic fields on the emitted light from astronomical objects can be investigated through polarization signatures in the spectrum as the energy level of atoms split and produce polarized components. The polarization state could be characterized by the Stokes vector, where the magnetic field strength in light-of-sight is imprinted on the Stokes $V$. As an independent measurement of the line response to the magnetic field, the Stokes $V$ data were adopted and used for cross-validation.
    
    We acquired the atlases of Stokes $V$ spectra of \cite{1984A&A...131..333S} (hereafter Stokes $V$) from the IRSOL data archive\footnote{https://www.irsol.usi.ch/en/data-archive/ftsv/}, the data were recorded using the Kitt Peak FTS polarimeter on April 30, 1979. The Stokes $V$ measurements observed an enhanced plage network that covers a range of 4104$-$4942\;\AA\ with a resolving power of 360,000. From the wavelength coverage of 4524$-$5580\;\AA\ and 5254$-$6907\;\AA, the Stokes spectra were obtained from a strong plage with spectral resolving powers ($R$) of 420,000 and 500,000, respectively. Together, these observations provide wavelength coverage for most of our region of interest, overlapping with our EXOhSPEC observations and the FTS McMath atlases. 
    
\begin{figure}
    \centering
    \includegraphics[width=0.90\textwidth]{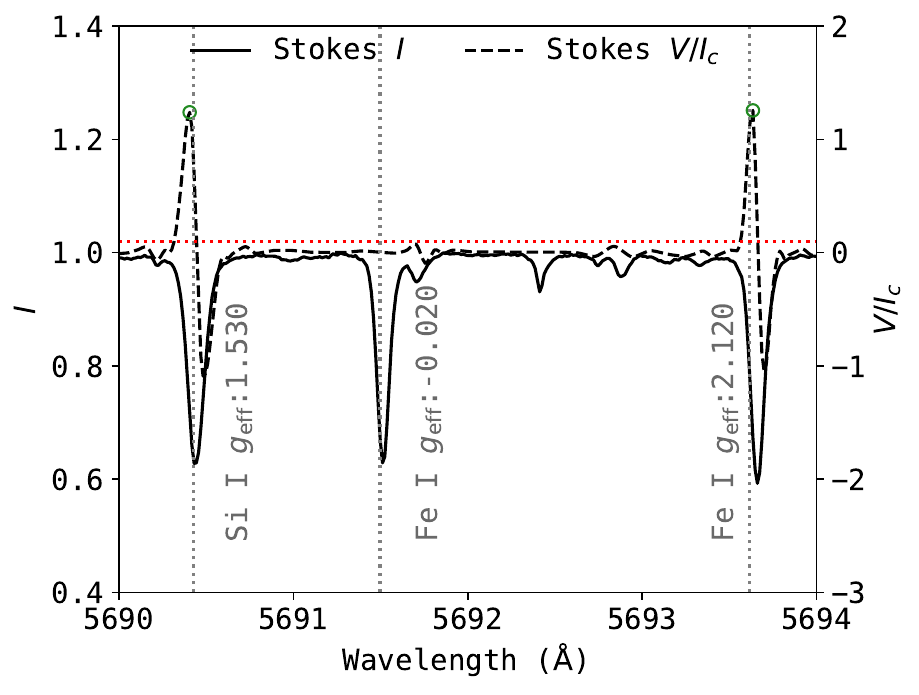}
    \caption{
    The plot shows the FTS atlases of the Stokes $I$ (solid line) and $V/I_{c}$ profiles (dashed line) for three similar strength absorption features marked with dotted lines. Close to the middle of the plot, the magnetically insensitive \ion{Fe}{1} 5691.496\;\AA\ line with ($g_{\rm eff}$) of -0.020, compares to the \ion{Si}{1} 5690.425\;\AA\ with ($g_{\rm eff}$) of 1.530 to the blue and the \ion{Fe}{1} 5693.616\;\AA\ with ($g_{\rm eff}$) of 2.120 to the red which are similar strength absorption lines but with much higher $g_{\rm eff}$. The horizontal red dotted line indicate the detection threshold of 5$\sigma$ while the green circle symbols mark the detected Stokes $V/I_{c}$ features from our pipeline. These selected solar spectral lines with automatically detected Stokes $V/I_{c}$ features are flagged with ``s" in Table~\ref{tab:lit_measure}.
    }
    \label{fig:Lit_stokes}
    \end{figure}

    Figure~\ref{fig:Lit_stokes} shows the normalized wavelet-smoothed Stokes $V$ data of three absorption lines: \ion{Si}{1} 5690.425\;\AA, \ion{Fe}{1} 5691.496\;\AA, and \ion{Fe}{1} 5693.616\;\AA, which exhibit nearly identical line depth in Stokes $I$ data. In contrast, their Stokes $V$ profiles exhibit significantly different amplitudes, which is reflected in the variation in their effective Land\'e g-factor ($g_{\rm eff}$). The $g_{\rm eff}$, characterizes the first-order magnetic sensitivity of the transition as a whole. It is calculated from the Land\'e factors and angular momenta of the lower and upper levels \citep{1982SoPh...77..285L}, rather than representing the Land\'e factor of either individual level. For our study, we identified all absorption lines that have the corresponding Stokes $V$ amplitude higher than 5$\sigma$ from the normalized level (horizontal red dotted line). We designated these with a Stokes flag ``s" to indicate magnetically-sensitive lines in the Stokes $V$ data.

    \begin{table}
    \centering
    \caption{The FTS McMath photosphere and sunspot (umbral) data with their observation date (Date), wavelength coverage ($\Delta \lambda$), instrument shift correction factor, respectively.} \label{tab:ftslog}
        \begin{tabular}{ccc}
        \hline
        Date  &   $\Delta \lambda$ (\AA)  & correction factor \\
        \hline
        \multicolumn{3}{c}{Photosphere}  \\
        \hline
        1983-02-23    & 6248-7406 & 1.0000013 \\
        1983-03-09    & 3570-4999 & 0.9999981 \\
        1983-10-18    & 4999-6248 & 1.0000018 \\
        \hline                                
        \multicolumn{3}{c}{Spot (Umbral)}     \\
        \hline                                
        1981-03-24   & 6059-6664 & 1.0000035  \\               
        1981-03-25   & 4290-5000 & 1.0000049  \\
                     & 5000-6059 & 0.9999985  \\
        1982-11-13   & 4998-6059 & 1.0000049  \\
        1983-06-16   & 3920-4291 & 1.0000077  \\
        \hline   
        \end{tabular}
    \end{table}

\section{Methodology} \label{sec:methodology} 

As stated in Section~\ref{sec:intro}, the variation in the spectral line profile is induced by multiple factors. To investigate the magnetic effect on spectral profiles, using the different dataset from Section~\ref{sec:observation}, we analyzed the line profile of the relatively magnetically inactive region (hereafter, photosphere) and the magnetically active region (hereafter, sunspot), supplemented by Stokes $V$ measurements. Under the influence of the magnetic field, the splitting of the absorption lines is induced (Zeeman effect), the spectral profile will be distorted, and we anticipate that the core of the line will be shallower and the line width will be broader as the magnetic strength increases (e.g.~\citet{lehman2015}). We quantify these effects by measuring the width and depth of line profiles in both regions and used them to build an empirical Zeeman-sensitivity index ($Z$-index). For each spectral line, variations that satisfy predefined criteria are assigned a score and then summed across all metrics to obtain the $Z$-index.  A larger Z-index indicates a larger aggregate score for the selected spot-to-photosphere profile changes. It is not a calibrated probability that those changes are magnetic in origin.

    \subsection{Criteria to build Zeeman-sensitivity index} 
    \label{ssec:criteria} 

   To investigate the effect of magnetic field on the spectral line profiles and establish magnetic sensitivity criteria, we compiled a set of absorption lines previously identified as magnetically sensitive and adopted them as reference profiles (hereafter we refer to these as the literature magnetic lines), with a total of 82 lines included. These literature magnetic lines were complied from multiple independent studies that differ in their observational data, line selection criteria, methodology, and related mechanism. The reference set is heterogeneous, some lines have direct Zeeman or polarimetric evidence, whereas others were identified empirically through correlations with magnetic-activity indicators. Consequently, profile changes within this set need not arise exclusively from Zeeman splitting or broadening, but may also reflect activity-related changes in atmospheric structure and line formation.  Therefore, the variation is not necessarily directly induced by the Zeeman effect alone, and the variation could be different between different observation data. For each line, the atomic properties taken from the VALD3 database, together with the Stokes $V$ amplitude that we derive for them, the corresponding literature sources, and the type of diagnostic of each line are summarized in Table~\ref{tab:litlines}.
   
\begin{figure*}[h!]
    \centering 
        \includegraphics[width=0.90\textwidth]{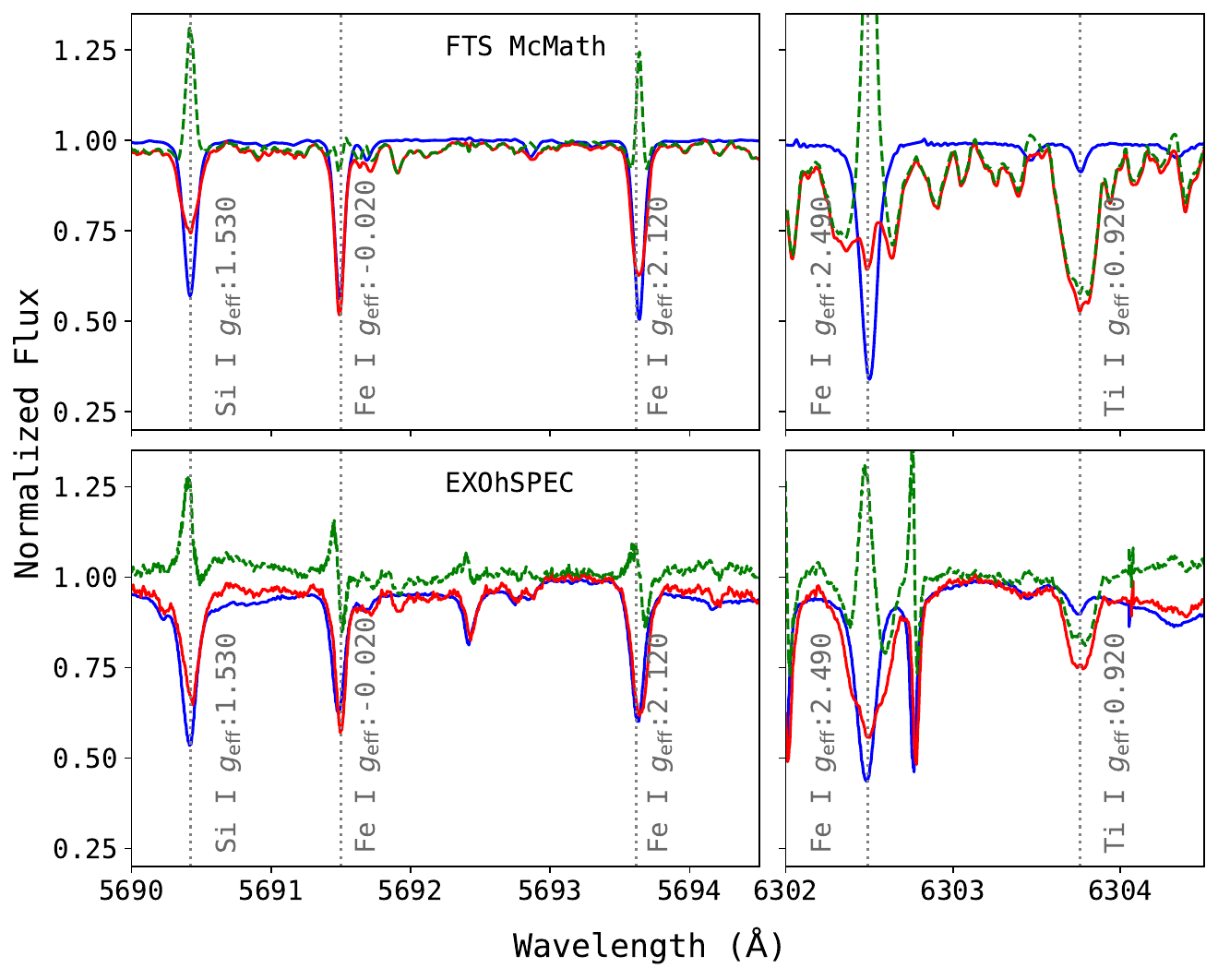}   
        \caption{Solar observations from FTS McMath (top panels) and EXOhSPEC data (lower panels). The photosphere spectrum (solid blue line) is compared with spot spectrum (red solid line). The ratio between spot and photosphere spectrum is displayed in dashed green line. The dotted gray line illustrate the spectral ratio between the sunspot and photosphere data flux and vertical dotted line indicate the line center with their atomic identification as gray text next to it. The literature magnetic lines \ion{Fe}{1} 6302.493\;\AA\ display a higher distortion in spectral profile shape and higher amplitude in flux ratio compared \ion{Fe}{1} 5691.496\;\AA\ and \ion{Fe}{1} 5693.616\;\AA. 
        }
        \label{fig:lit_sample}
    \end{figure*}

   Using the literature magnetic lines, we compared photospheric (quiet-Sun) and sunspot (magnetically active-Sun) spectra to examine differences in their absorption profiles. The variation in the pattern of the line profile depends on the characteristics of the sunspot and the atomic properties (see figures 4 and 5 of \cite{1994A&A...291..622C}). In Figure~\ref{fig:lit_sample}, the photospheric and sunspot spectra of the FTS McMath and EXOhSPEC data around 5691 \AA\ and 6302 \AA\ are shown. In the right panels, the spectral line profiles and the sunspot-to-photosphere intensity ratio of the literature lines \ion{Fe}{1} 6302.493\;\AA\ with $g_{\rm eff}$ of 2.490, clearly exhibit pronounced triplet Zeeman splitting with a significantly larger amplitude in the spectral ratio than that observed for \ion{Fe}{1} 5691.496\;\AA, \ion{Fe}{1} 5693.616\;\AA, and \ion{Ti}{1} 6303.757\;\AA\ with a lower $g_{\rm eff}$ value of -0.020, 2.120 and 0.920 displays in left panels, respectively
   
   Based on the morphological comparison and the sunspot-to-photosphere intensity ratio as shown in Figure~\ref{fig:lit_sample}, the spectral profile variation exhibits a consistent change in line width and flux variation, with variation in magnitudes related to $g_{\rm eff}$. Signatures of the Zeeman effect remain detectable in the lower-resolution EXOhSPEC data, however, with reduced amplitude. Therefore, we quantified the degree of profile variation of the line width by measuring the change from sunspot-to-photosphere in the full width at half maximum (FWHM) and the line core normalized flux level at the deepest point of the absorption line (cFlux). These quantities were obtained using Gaussian fitting applied to FTS McMath and EXOhSPEC photosphere and sunspot data. The automated measurement was carried out by applying the selection window for region of interest of 2.5 times the line width to include the continuum region. Of the 82 lines, 78 were measurable; the remaining lines were too strongly blended (see the discussion in Section~\ref{ssec:can_line}).
    
    Using the measured values of FWHM and cFlux, we calculated the differences between the value obtained from photospheric and sunspot data. Because the intrinsic properties of spectral lines differ, the degree of variation also varies from line to line; therefore, we express these variations as percentages relative to a reference value. The quiet-Sun is referred to as the state of minimum activity, the measured value of of the photosphere atlas were used as a reference and expressed in equation~\ref{eq:delta} for FWHM and applies similarly to cFlux.

    \begin{equation}
    \label{eq:delta}
        \Delta FWHM = \rm \frac{FWHM_{spot} - FWHM_{photosphere}}{FWHM_{photosphere}}
    \end{equation}

\begin{figure*}[h!]
    \centering 
        \includegraphics[width=0.45\textwidth]{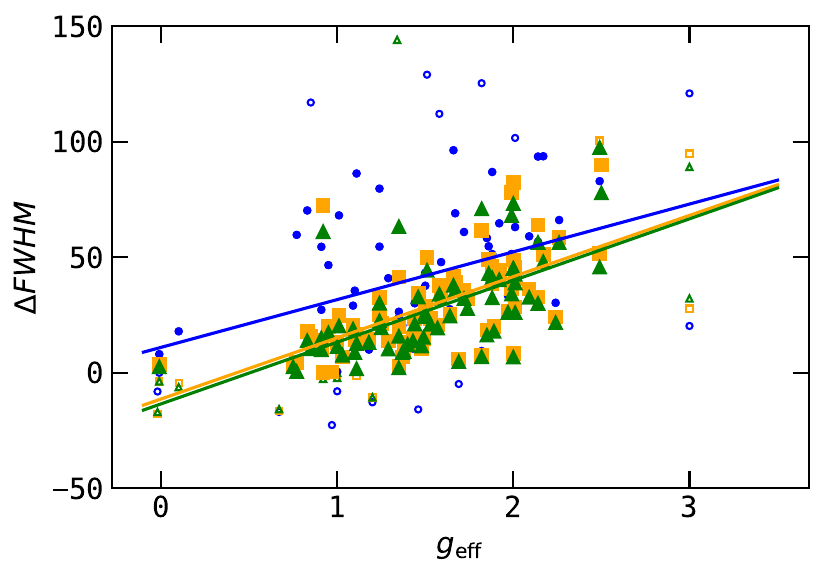}
        \includegraphics[width=0.45\textwidth]{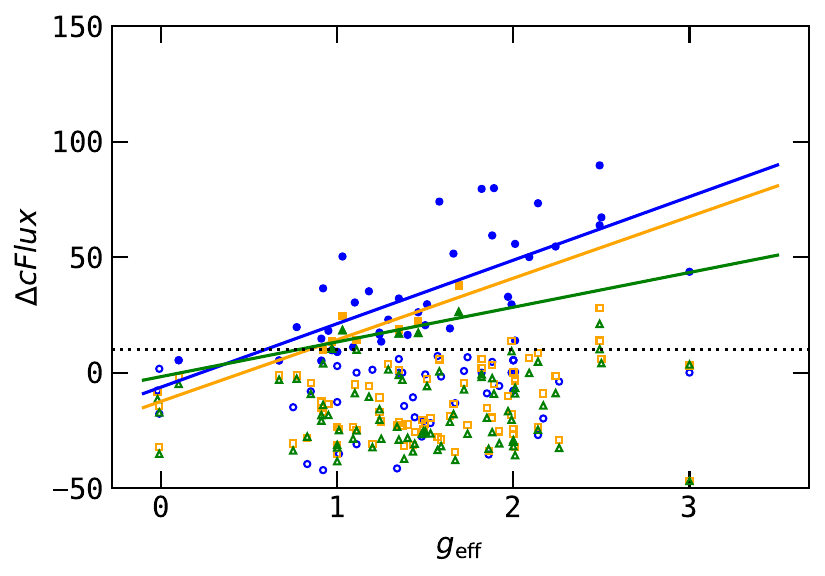}
        \caption{
        The variation of literature magnetic lines spectral profile's with the effective Land\'e g-factor ($g_{\rm eff}$). The variation of $\Delta FWHM$ (left panel) and $\Delta cFlux$ (right panel) of FTS McMath, EXOhS05 and EXOhS25 are plotted in blue circle, yellow square and green triangle, respectively. The solid blue, yellow and green lines illustrates the linear regression of FTS McMath, EXOhS05 and EXOhS25 data sets, respectively. The open symbols represent the data point which are not included in regression fitting (see Section~\ref{ssec:criteria})
        \label{fig:dis_lit} and the dotted black line represent the 10\% of variation in $\Delta cFlux$.
        }
    \end{figure*}

    We attempted to find proxies for line shape variation that correlated with the magnetic field. In Section~\ref{ssec:stoks}, we see that the responses in Stokes $V$ features are related to $g_{\rm eff}$, which is related to the line response to the magnetic field. Hence, $\Delta FWHM$ and $\Delta cFlux$ were plotted against $g_{\rm eff}$ to evaluate their correlation and are shown in Figure~\ref{fig:dis_lit}. To account for the potential non-proportional variation in $\Delta FWHM$ and $\Delta cFlux$ relative to $g_{\rm eff}$, we independently investigated their correlation with $g_{\rm eff}$.  In the left panel, the consistent correlation between $\Delta FWHM$ and $g_{\rm eff}$ are detected in all three datasets, where FTS McMath (blue circle) exhibits a higher variation compared to EXOhS05 (yellow square) and EXOhS25 (green triangle). The regression fits were applied independently for the two profile metrics. For the $\Delta FWHM$ regression, we include lines with 0\% $<$ $\Delta FWHM$ $<$ 100\% displayed as the filled symbols. For the $\Delta cFlux$ regression, we included lines with $\Delta cFlux$ $>$ 10\%, irrespective of their $\Delta FWHM$. The right panel shows the $\Delta cFlux$ distribution, with two distinct groups are clearly visible in the FTS McMath data: (1) no significant correlation for lines with $\Delta cFlux$ less than 10\% (represented by the dotted black line) and (2) a positive correlation for lines with $\Delta cFlux$ greater than 10\%. The regression fit includes lines with $\Delta cFlux$ $>$ 10\%, regardless of whether their $\Delta FWHM$ $<$ 0\%. Lines with ($g_{\rm eff}$ $>$ 2.5), show a large scatter are excluded and represented by an open symbol. Broadening does not necessarily produce a shallower core because changes in line strength and blending can also affect the measured core flux. Although the three datasets have different gradients and scatter, they all follow the same overall trend, suggesting a common relation between line-profile variations and magnetic sensitivity characterization.

    The initial thresholds were $\Delta{FWHM}>100\%$ and $\Delta c{Flux}>50\%$. With these thresholds, 22 of the 78 measurable literature lines received $Z$-index = 0. We subsequently adopted lower thresholds to retain more modest profile responses. This adjustment defines an empirical selection scheme; it does not establish that every retained response is caused by Zeeman broadening because the literature reference sample includes both direct magnetic diagnostics and broader activity-sensitive indicators. 
    
\begin{figure*}
        \centering
        \includegraphics[width=0.85\linewidth]{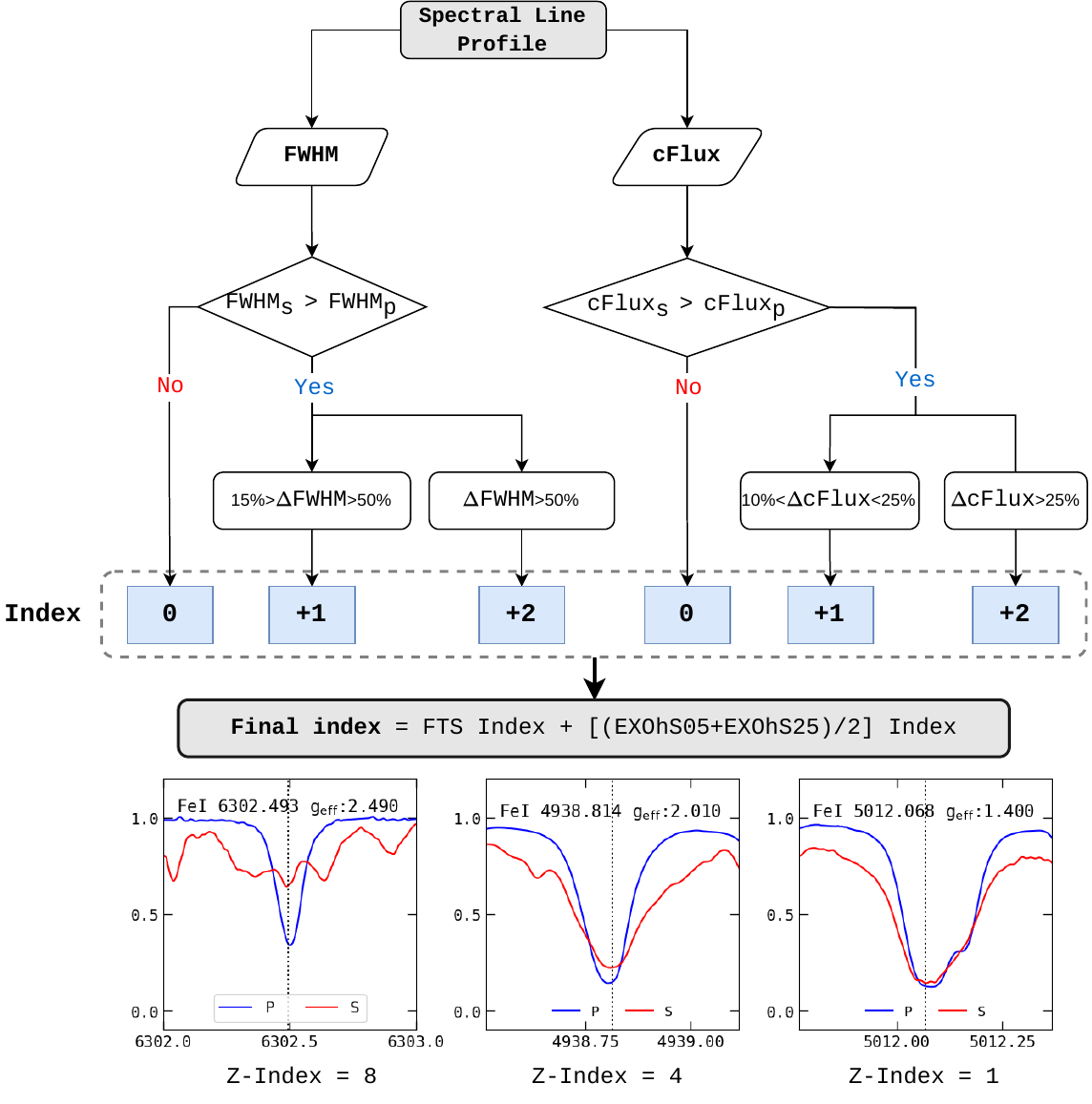}
        \caption{The criteria and $Z$-index for magnetic field sensitivity of the absorption line. The line profile parameters used for the criteria consist of i) Full width at Half maximum (FWHM) and ii) the core flux (cFlux) measured from three datasets. The lines are scored when they meet the condition, and the score from EXOhS05 and EXOhS25 are averaged and then sum with FTS McMath score. In lower panel plots, the line profiles of the photosphere are shown in blue, while the spot is depicted in red with line identification label. The example plots of literature magnetic lines  range from less sensitive ($Z$-index = 1) to highly sensitive ($Z$-index = 8). This methodology is also adopted for evaluation of the temperature-sensitivity index ($T$-index).}
        \label{fig:methodology}
    \end{figure*}

    Finally, we define the criteria for the level of line response to the magnetic field with our so-called $Z$-index using the criteria and methodology displayed in Figure~\ref{fig:methodology}. The line with $\Delta FWHM <$ 15\% receives an index of 0, 15\% $< \Delta FWHM <$ 50\% counts as 1 index, and the line with $\Delta FWHM >$ 50\% counts as 2 index. For the $\Delta cFlux$ score, the line with $\Delta cFlux <$ 10\% receives an index of 0, 10\% $< \Delta cFlux <$ 25\% yield index 1, and $\Delta cFlux >$ 25\% yield index 2. For each dataset, the partial index is the sum of its FWHM and core-flux component scores. The final index is $Z=S_{\rm FTS}+[(S_{\rm S05}+S_{\rm S25})/2]$, where [ ] denotes rounding upwards to the next integer. The two EXOhSPEC partial indices are averaged before rounding. Averaging prevents the EXOhSPEC observations from receiving twice the weight of the single FTS comparison while retaining information from both EXOhSPEC spot selections. Nevertheless averaging may reduce the sensitivity to responses found only in the darkest umbral spectrum. Using the criteria, from a total of 78 lines in the identified literature, we find that one of $Z$-index = 8, one of $Z$-index = 7,  two lines of $Z$-index = 6, nine of $Z$-index = 5, 16 of the $Z$-index = 4, 20 of the $Z$-index = 3, 13 of $Z$-index = 2, 6 of $Z$-index = 1, and 10 of $Z$-index = 0 were identified. The measurement and the $Z$-index evaluated for 78 the literature magnetic lines are listed in Table~\ref{tab:lit_measure}.
    
    A literature classification as magnetically or activity sensitive does not guarantee a non-zero $Z$-index in the present datasets. A zero score indicates that the measured changes do not exceed our adopted thresholds, rather than demonstrating magnetic insensitivity. Differences in the original diagnostic, spectral resolution, spot conditions, and blending can contribute to this outcome. For example, \ion{Fe}{1} 5269.537\;\AA\ and \ion{Fe}{1} 5371.489\;\AA\ are strong lines that are nearly saturated; therefore, the variation is very subtle and becomes undetectable when the spectral resolution decreases. The \ion{Fe}{1} 5107.447\;\AA, \ion{Fe}{1} 6094.372\;\AA, and \ion{Si}{1} 6237.319\;\AA\ lines are located in the TiO $\alpha$ and $\gamma$\' \ bands, so the spot spectra data in these regions are highly contaminated with molecular lines. These lines were identified to be Zeeman sensitive based on the study of Stokes $V$ data, and we could detect the Stokes $V$ feature of these lines from the Solar Stokes ATLAS as denoted by ``s" in the last column of Table~\ref{tab:lit_measure}. 

    This also means that the reliance on single indicators of magnetic field strength across different measurements needs to be made with caution; therefore, current atlases that provide a variety of empirical indicators are necessary. In particular, spectroscopic inferences of the physical parameters of Sun-like stars made with any lines that are magnetically sensitive are unlikely to be reliable when high-precision parameters are sought. Given the discrepancy of the obtained $Z$-index value for the literature magnetic lines, the effects of temperature were taken into account, as temperature is a well known factor that plays a significant role in the variation of the spectral profile


\clearpage
\begin{deluxetable*}{ccccccll|ccccccll}
\tabletypesize{\scriptsize}
\tablecaption{The selected 78 literature line identified as magnetically  sensitive line in Solar spectrum. The lines center VALD wavelength ($\lambda$), element and ionization state (Elem), oscillator strength ($\log gf$), effective Land\'e $g$-factor ($g_{\rm eff}$), excitation potential (EP), amplitude of Stokes $V$ profile in units of continuum intensity level ($V/I_{\rm c}$), identified reference, and the type of line diagnosis method. Lines without detectable Stokes $V$ feature are marked as `\nodata'.}
\label{tab:litlines}
\tablehead{
$\lambda$ (\AA) & Elem & $\log gf$ & $g_{\rm eff}$ & EP (eV) & Stokes & reference & Type &  $\lambda$ (\AA)& Elem & $\log gf$ & $g_{\rm eff}$ & EP (eV) & Stokes & reference& Type
}
\startdata
    4375.929 & \ion{Fe}{1} & -3.031 & 1.490 & 0.000 & 3.412 & W18     & A & 5371.489 & \ion{Fe}{1} & -1.645 & 1.000 & 0.958 & 1.737 & W18    & A\\
    4425.997 & \ion{V}{1}  & -0.930 & 2.040 & 0.287 &\nodata& W18     & A & 5379.573 & \ion{Fe}{1} & -1.514 & 1.100 & 3.695 & 1.691 & S05    & M\\
    4427.309 & \ion{Fe}{1} & -2.924 & 1.480 & 0.052 & 3.395 & W18     & A & 5381.022 & \ion{Ti}{2} & -1.970 & 0.920 & 1.566 & 1.686 & S05    & M\\
    4461.652 & \ion{Fe}{1} & -3.210 & 1.530 & 0.087 & 3.697 & W18     & A & 5394.670 & \ion{Mn}{1} & -3.503 & 1.860 & 0.000 & 0.889 & L15    & Z\\
    4545.953 & \ion{Cr}{1} & -1.370 & 1.920 & 0.941 & 3.784 & L15     & A & 5397.127 & \ion{Fe}{1} & -1.993 & 1.430 & 0.915 & 2.679 & W18    & A\\
    4571.091 & \ion{Cr}{1} & -1.680 & 1.440 & 3.013 & 2.504 & W18     & A & 5405.774 & \ion{Fe}{1} & -1.844 & 0.750 & 0.990 & 1.737 & W18    & A\\
    4591.391 & \ion{Cr}{1} & -1.740 & 2.000 & 0.968 & 2.635 & L15     & Z & 5429.696 & \ion{Fe}{1} & -1.879 & 1.380 & 0.958 & 2.437 & W18    & A\\
    4602.941 & \ion{Fe}{1} & -2.209 & 1.740 & 1.485 & 3.113 & L15,W18 & Z, A & 5432.539 & \ion{Mn}{1} & -3.795 & 2.140 & 0.000 & 0.686 & L15,W18& Z, A\\
    4611.279 & \ion{Fe}{1} & -0.440 & 1.890 & 3.654 & 2.153 & L15     & Z & 5434.523 & \ion{Fe}{1} & -2.122 &-0.010 & 1.011 &\nodata& L11,W18& Z, A\\
    4616.124 & \ion{Cr}{1} & -1.190 & 1.670 & 0.983 & 2.803 & L15     & Z & 5436.295 & \ion{Fe}{1} & -1.540 & 1.290 & 4.387 & 1.225 & L11    & Z\\
    4626.173 & \ion{Cr}{1} & -1.330 & 2.010 & 0.968 & 3.051 & L15     & Z & 5436.588 & \ion{Fe}{1} & -2.964 & 1.820 & 2.279 & 1.500 & L11    & Z\\
    4635.846 & \ion{Fe}{1} & -2.358 & 2.090 & 2.845 & 2.016 & L15     & Z & 5497.516 & \ion{Fe}{1} & -2.849 & 2.260 & 1.011 & 4.309 & L15,W18& Z, A\\
    4673.164 & \ion{Fe}{1} & -1.059 & 1.820 & 3.654 & 2.204 & L15     & Z & 5501.465 & \ion{Fe}{1} & -3.047 & 1.880 & 0.958 & 4.785 & L15,W18& Z, A\\
    4690.138 & \ion{Fe}{1} & -1.645 & 2.140 & 3.686 & 2.053 & L15     & Z & 5506.778 & \ion{Fe}{1} & -2.797 & 2.000 & 0.990 & 5.160 & L15,W18& Z, A\\
    4704.948 & \ion{Fe}{1} & -1.570 & 2.490 & 3.686 & 2.632 & L15     & Z & 5707.049 & \ion{Fe}{1} & -2.400 & 1.370 & 3.642 & 0.633 & W18    & A\\
    4754.040 & \ion{Mn}{1} & -0.088 & 1.640 & 2.282 & 2.623 & L15     & Z & 6013.510 & \ion{Mn}{1} & -0.352 & 1.720 & 3.072 & 1.952 & W18    & A\\
    4768.320 & \ion{Fe}{1} & -1.149 & 1.180 & 3.686 & 1.710 & L15     & Z & 6093.642 & \ion{Fe}{1} & -1.500 & 0.770 & 4.608 & 0.624 & L11    & Z\\
    4783.430 & \ion{Mn}{1} & 0.033  & 1.970 & 2.298 & 3.125 & L15     & Z & 6094.372 & \ion{Fe}{1} & -1.940 & 0.670 & 4.652 & 0.285 & L11    & Z\\
    4827.453 & \ion{V}{1}  & -1.470 & 1.340 & 0.040 & 0.107 & W18     & A & 6149.246 & \ion{Fe}{2} & -2.720 & 1.350 & 3.889 & 1.952 & S05    & M\\
    4848.882 & \ion{Fe}{1} & -3.137 & 2.010 & 2.279 & 1.165 & L15     & Z & 6173.334 & \ion{Fe}{1} & -2.880 & 2.500 & 2.223 & 3.354 & S05    & M\\
    4878.211 & \ion{Fe}{1} & -0.888 & 3.000 & 2.885 & 1.400 & L15     & Z & 6191.557 & \ion{Fe}{1} & -1.417 & 0.910 & 2.433 & 2.978 & W18    & A\\
    4903.310 & \ion{Fe}{1} & -0.926 & 2.240 & 2.882 & 2.705 & L15     & Z & 6200.312 & \ion{Fe}{1} & -2.437 & 1.510 & 2.609 & 2.828 & P00    & P\\
    4923.921 & \ion{Fe}{2} & -1.320 & 1.690 & 2.891 & 2.782 & L15     & Z & 6213.429 & \ion{Fe}{1} & -2.482 & 2.000 & 2.223 & 3.981 & P00,L15& P, Z\\
    4938.814 & \ion{Fe}{1} & -1.077 & 2.010 & 2.876 & 3.476 & L15     & Z & 6215.143 & \ion{Fe}{1} & -1.320 & 0.850 & 4.186 & 1.171 & P00    & P\\
    4942.495 & \ion{Cr}{1} & -2.294 & 1.850 & 0.941 & 1.007 & L15     & Z & 6219.280 & \ion{Fe}{1} & -2.433 & 1.660 & 2.198 & 3.952 & P00,L15& P, Z\\
    4964.927 & \ion{Cr}{1} & -2.527 & 2.170 & 0.941 & 1.210 & L15     & Z & 6226.734 & \ion{Fe}{1} & -2.220 & 1.350 & 3.884 & 0.800 & P00    & P\\
    4967.897 & \ion{Fe}{1} & -0.491 & 1.880 & 4.191 & 2.666 & L15     & Z & 6230.722 & \ion{Fe}{1} & -1.281 & 1.240 & 2.559 & 3.618 & P00,W18& P, A\\
    4994.129 & \ion{Fe}{1} & -3.080 & 1.500 & 0.915 & 3.531 & W18     & A & 6232.640 & \ion{Fe}{1} & -1.223 & 1.990 & 3.654 & 3.565 & P00    & P\\
    5012.068 & \ion{Fe}{1} & -2.642 & 1.400 & 0.859 & 3.267 & W18     & A & 6237.319 & \ion{Si}{1} & -0.975 & 0.970 & 5.614 & 0.995 & P00    & P\\
    5044.211 & \ion{Fe}{1} & -2.038 & 1.770 & 2.851 & 2.720 & L15     & Z, A & 6238.386 & \ion{Fe}{2} & -2.754 & 1.460 & 3.889 & 1.970 & P05    & P\\
    5051.634 & \ion{Fe}{1} & -2.795 & 1.350 & 0.915 & 2.639 & W18     & A & 6244.466 & \ion{Si}{1} & -1.091 & 1.110 & 5.616 & 0.886 & P00    & P\\
    5083.338 & \ion{Fe}{1} & -2.958 & 1.250 & 0.958 & 3.241 & W18     & A & 6246.318 & \ion{Fe}{1} & -0.733 & 1.580 & 3.603 & 3.594 & P00    & P\\
    5107.447 & \ion{Fe}{1} & -3.087 & 1.000 & 0.990 & 2.558 & W18     & A & 6247.557 & \ion{Fe}{2} & -2.310 & 1.030 & 3.892 & 2.433 & P00    & P\\
    5110.413 & \ion{Fe}{1} & -3.760 & 1.570 & 0.000 & 2.256 & W18     & A & 6252.555 & \ion{Fe}{1} & -1.687 & 0.950 & 2.404 & 3.159 & P00,W18& P, A\\
    5150.839 & \ion{Fe}{1} & -3.003 & 1.500 & 0.990 & 3.599 & W18     & A & 6258.102 & \ion{Ti}{1} & -0.390 & 1.010 & 1.443 & 1.389 & P00    & P\\
    5194.941 & \ion{Fe}{1} & -2.090 & 1.090 & 1.557 & 2.909 & W18     & A & 6258.707 & \ion{Ti}{1} & -0.412 & 1.110 & 1.460 & 1.552 & P00    & P\\
    5227.189 & \ion{Fe}{1} & -1.228 & 1.000 & 1.557 & 1.776 & W18     & A & 6261.099 & \ion{Ti}{1} & -0.530 & 0.830 & 1.430 & 1.088 & P00    & P\\
    5247.050 & \ion{Fe}{1} & -4.946 & 1.990 & 0.087 & 2.992 & S05     & M & 6302.493 & \ion{Fe}{1} & -0.968 & 2.490 & 3.686 & 3.900 & S05    & M\\
    5250.209 & \ion{Fe}{1} & -4.938 & 3.000 & 0.121 & 3.154 & S05,W18 & M, A & 6303.757 & \ion{Ti}{1} & -1.580 & 0.920 & 1.443 & \nodata & S05  & M\\
    5269.537 & \ion{Fe}{1} & -1.321 & 1.200 & 0.859 & 1.523 & W18     & A & 6393.600 & \ion{Fe}{1} & -1.432 & 0.910 & 2.433 & 2.830 & W18    & A\\
    5348.314 & \ion{Cr}{1} & -1.210 & 1.590 & 1.004 & 3.237 & L15     & Z & 6430.845 & \ion{Fe}{1} & -2.006 & 1.240 & 2.176 & 3.830 & W18    & A\\
\enddata
\tablecomments{Z: Zeeman broadening, P: spectropolarimetry, M: spectral modeling, A: empirical activity indicator}
\tablerefs{(P00) \citet{Plachinda2000ApJ}; (S05) \citet{Solana2005}; (L11) \citet{Lozitsky2011}; (L15) \citet{lehman2015}; (W18) \citet{2018AJ....156..180W}}
\end{deluxetable*}

    \subsection{The temperature-sensitivity index} 
    \label{ssec:temperature} 
    The photosphere and spot regions of the Sun differ not only in magnetic field but also in temperature, which induced the spectral profile distortion. In detail, we expect that the temperature differences between sunspots and the photosphere vary between the different solar atlases \citep{2025A&A...702A..97H}, which we use more than the impact of other parameters. Therefore, we need the temperature-sensitivity index ($T$-index) to express the prediction of the line response to temperature variation. For example, \cite{Solana2005} studied the sensitivity of the line profile and found that the Zeeman triplets \ion{Fe}{1} 6302.493\;\AA\ which have a $g_{\rm eff}$ of 2.490 demonstrate that the line profile varies due to perturbation from both magnetic fields and temperature.  
    
    In order to evaluate the temperature sensitivity of the spectral lines that can be compared with the $Z$-index, synthetic spectra representing the photosphere and sunspot were generated with adopted solar abundance \citet{2005ASPC..336...25A}, $\log g$ = 4.437, and $\xi_{t}$ = 2.0 km $\rm s^{-1}$, using the SYNTHE stellar model synthesis code \citep{2005MSAIS...8...14K} with R$\sim$480,000 based on the spectral resolution of the FTS McMath data. Before determining the EXOhSPEC temperatures, we convolved the synthetic spectra with a Gaussian instrumental profile corresponding to a resolving power (R) of 70,000, matching the observations. The temperature representing the photosphere and sunspot for the FTS McMath and EXOhSpec data was determined by comparing the synthetic spectrum with the observation. The cooler component within the sunspot allows the formation of molecular lines (e.g., CH, CO, $\rm H_{2}$, MgH, OH, and TiO), significantly increasing the complexity of the observed spectrum. In addition, the formation of each absorption line is different, where our analysis is limited to atomic lines and excluding molecular contributions. Instead of full-spectrum fitting, we adopted the temperature indicator lines \ion{Fe}{1} 4250.787\;\AA\ ($g_{\rm eff}$=0.940), \ion{Cr}{1} 4254.352\;\AA\ ($g_{\rm eff}$=1.370), and \ion{Fe}{1} 4260.474\;\AA\ ($g_{\rm eff}$=1.590) following \cite{2009ssc..book.....G}. Using synthetic spectra with $T_{\rm eff}$ ranging from 3750 K to 5750 K with a 100 K temperature grid and a conventional temperature of 5777 K (hereafter $T_{\rm syn}$ spectra). As a result, we obtain $T_{\rm eff}$ of 5777 for sun photosphere and $T_{\rm eff}$ of 5250 $\pm$ 100 K for FTS McMath sunspot spectrum and 5550 $\pm$ 100 K for our EXOhSPEC spectra based on the sum of squared residuals between observation and synthetic spectra for the 4248-4262\;\AA\ region. The quoted $\pm$ 100 K reflects the spacing of the synthetic temperature grid, rather than a statistical confidence interval or a complete systematic uncertainty. The equal temperature yield for EXOhS05 and EXOhS25 spectra shown that both datasets were in the vicinity of the of each other. The effective temperature estimation of the sunspot is technique- and model-dependent as \cite{2026PASJ...78.1444U} obtained CaH and TiO $T_{\rm eff}$=4000 K for umbral, while \cite{2025AJ....170..209K} report 5170 K as global $T_{\rm eff}$ for sunspot. We note that the variety of apparent sunspot temperatures means that the absolute values of our $T$-index will not be consistent with wavelength but that it still offers insight since within the range of temperatures we consider the atomic lines we used to either become monotonically stronger or weaker towards lower temperature.

    Using synthetic spectra with $T_{\rm eff}$ of 5250, 5550 and 5777 K (hereafter $T_{\rm syn}$ spectra), corresponding to the best fit temperature for the FTS umbral, EXOhSPEC sunspot and photosphere spectra, respectively, we quantify the $T$-index of each spectral line following the same methodology as used for the $Z$-index. The FWHM and cFlux of each spectral line in three $T$syn spectra were measured, then $\Delta FWHM$ and $\Delta cFlux$ for the FTS McMath model were calculated from $T\rm{syn_{5250K}}$ - $T\rm{syn_{5777K}}$ and $T\rm{syn_{5550K}}$ - $T\rm{syn_{5777K}}$ for the EXOhSPEC model. 
    
    Adopting the same sensitivity thresholds as the $Z$-index, we obtain a $T$-index for literature magnetic lines range from 0 to 4 which is included alongside the $Z$-index in Table~\ref{tab:lit_measure}. Note that these indices operate on different scales as the $Z$-index is derived from empirical data influenced by multiple factors, whereas the $T$-index relies on solar models with different temperature. A $T$-index of 0 does not imply general temperature insensitivity, instead it quantifies the temperature effect on a line variation that resembles the Zeeman broadening. For example, the \ion{Fe}{1} 5250.209\;\AA\ with $g_{\rm eff}$ of 3.0 is found by  \cite{2021A&A...652A.161Q} as having a strong temperature sensitivity using a different diagnostic approach, however, we obtain a $T$-index of 0 and $Z$-index of 6. Alternatively, changes in the strong \ion{Fe}{1} 5434.523\;\AA\ line with $g_{\rm eff}$ of -0.010, has a $T$-index of 2, $Z$-index of 0 and  an undetectable Stokes $V$ are probably due to temperature. In the right panel of Figure~\ref{fig:dis_lit}, the large scatter in the two lines with $g_{\rm eff}$ = 3.0 are \ion{Fe}{1} 4878.211\;\AA\ and \ion{Fe}{1} 5250.209\;\AA\, which yield a $Z$-index of 2 and 6 but a $T$-index of 2 and 0, demonstrating the effect of temperature on line variation even on lines with the largest $g_{\rm eff}$ values. These examples illustrate the model- and diagnostic-dependent nature of the $T$-index.

    However, the use of synthetic spectra introduces limitations arising from uncertainties in the atomic and molecular line databases, as well as assumptions inherent in the atmospheric models. Consequently, some absorption features present in the observed spectra are absent or insufficiently reproduced in the synthetic spectra, preventing a reliable determination of the $T$-index. Examples include the first three lines listed in Table~\ref{tab:lit_measure}, for which no reliable counterparts are identified in synthetic spectra.
    
\clearpage        
\startlongtable
\begin{deluxetable*}{clc|rr|rr|rr|ccc}
\tablecaption{The measurement and sensitivity index for the literature magnetic lines in the observed solar spectrum. The information of each line consists of 
$\lambda$: wavelength of the line center from VALD database
-- Elem: atomic species and their ionization state
-- $g_{\rm eff}$: the effective Land\'e g-factor
-- $\Delta FWHM$: the difference between FWHM of sunspot and photosphere 
-- $\Delta cFlux$ : the difference between cFlux of sunspot and photosphere 
-- $Z$-index : Zeeman-sensitivity index of the line based on our criteria. 
-- $T$-index : Temperature-sensitivity index evaluated from synthetic spectra using the same methodology as $Z$-index.
-- sflag : The flag for Stokes $V$ profile detectability within the 5$\sigma$  detection threshold.
}
\label{tab:lit_measure}
\tabletypesize{\scriptsize}
\tablehead{
\multicolumn{3}{c}{}   &
\multicolumn{2}{c}{FTS McMath} & 
\multicolumn{2}{c}{EXOhS05} & 
\multicolumn{2}{c}{EXOhS25} &
\multicolumn{2}{c}{}&
\colhead{flags}\\
\cline{12-12}
\colhead{$\lambda$ (\AA)}& \colhead{Elem} &  \colhead{$g_{\rm eff}$} & 
\colhead{$\Delta FWHM$}& \colhead{$\Delta cFlux$}  &
\colhead{$\Delta FWHM$}& \colhead{$\Delta cFlux$}  &
\colhead{$\Delta FWHM$} & \colhead{$\Delta cFlux$} &   
\colhead{$Z$-index} & \colhead{$T$-index} & \colhead{Stokes}
}
\startdata
4375.929 & \ion{Fe}{1} & 1.490 & 12 & -21 & 15 & -24 & 15 & -25 & 1 & - & s\\
4427.309 & \ion{Fe}{1} & 1.480 & 9 & -28 & 11 & -20 & 12 & -27 & 0 & - & s\\
4461.652 & \ion{Fe}{1} & 1.530 & 20 & -22 & 23 & -20 & 21 & -26 & 2 & - & s\\
4545.953 & \ion{Cr}{1} & 1.920 & 65 & -6 & 44 & -25 & 40 & -31 & 3 & 1 & s\\
4571.091 & \ion{Cr}{1} & 1.440 & 30 & -19 & 23 & -26 & 21 & -31 & 2 & 1 & s\\
4591.391 & \ion{Cr}{1} & 2.000 & 187 & -8 & 8 & -24 & 7 & -29 & 2 & 2 & s\\
4602.941 & \ion{Fe}{1} & 1.740 & 35 & 7 & 32 & -23 & 28 & -26 & 2 & 2 & s\\
4611.279 & \ion{Fe}{1} & 1.890 & 44 & 80 & 20 & -5 & 18 & -9 & 4 & 2 & s\\
4616.124 & \ion{Cr}{1} & 1.670 & 69 & -13 & 39 & -34 & 36 & -38 & 3 & 2 & s\\
4626.173 & \ion{Cr}{1} & 2.010 & 63 & 0 & 41 & -32 & 39 & -36 & 3 & 1 & s\\
4635.846 & \ion{Fe}{1} & 2.090 & 59 & 50 & 36 & 6 & 33 & 0 & 5 & 0 & s\\
4673.164 & \ion{Fe}{1} & 1.820 & 9 & 80 & 7 & 6 & 7 & -2 & 2 & 2 & s\\
4690.138 & \ion{Fe}{1} & 2.140 & 57 & 73 & 33 & 9 & 30 & 5 & 5 & 0 & s\\
4704.948 & \ion{Fe}{1} & 2.490 & 83 & 64 & 51 & 14 & 46 & 10 & 7 & 0 & s\\
4754.040 & \ion{Mn}{1} & 1.640 & 27 & 19 & 25 & -19 & 24 & -21 & 3 & 2 & s\\
4768.320 & \ion{Fe}{1} & 1.180 & 10 & 35 & 14 & -6 & 13 & -10 & 2 & 1 & s\\
4783.430 & \ion{Mn}{1} & 1.970 & 33 & 33 & 26 & -10 & 26 & -17 & 4 & 2 & s\\
4827.453 & \ion{V}{1} & 1.340 & 251 & -41 & 175 & -23 & 144 & -23 & 4 & 0 & s\\
4848.882 & \ion{Fe}{1} & 2.010 & 102 & 14 & 46 & -4 & 43 & -7 & 4 & 0 & s\\
4878.211 & \ion{Fe}{1} & 3.000 & 20 & 0 & 28 & -47 & 32 & -47 & 2 & 2 & s\\
4903.310 & \ion{Fe}{1} & 2.240 & 30 & 55 & 24 & -2 & 22 & -9 & 4 & 2 & s\\
4923.921 & \ion{Fe}{2} & 1.690 & -5 & 187 & 6 & 38 & 5 & 26 & 4 & 1 & s\\
4938.814 & \ion{Fe}{1} & 2.010 & 39 & 56 & 28 & -3 & 26 & -9 & 4 & 1 & s\\
4942.495 & \ion{Cr}{1} & 1.850 & 58 & -9 & 18 & -15 & 16 & -20 & 3 & 1 & s\\
4964.927 & \ion{Cr}{1} & 2.170 & 94 & -20 & 51 & -9 & 48 & -14 & 4 & 0 & s\\
4967.897 & \ion{Fe}{1} & 1.880 & 87 & 59 & 39 & 3 & 32 & -2 & 5 & 1 & s\\
4994.129 & \ion{Fe}{1} & 1.500 & 43 & -1 & 27 & -22 & 24 & -26 & 2 & 2 & s\\
5012.068 & \ion{Fe}{1} & 1.400 & 12 & 16 & 13 & -22 & 12 & -28 & 1 & 2 & s\\
5044.211 & \ion{Fe}{1} & 1.770 & 54 & 46 & 34 & -1 & 30 & -7 & 5 & 1 & s\\
5051.634 & \ion{Fe}{1} & 1.350 & 24 & 6 & 3 & -22 & 2 & -29 & 1 & 2 & s\\
5083.338 & \ion{Fe}{1} & 1.250 & 26 & 13 & 21 & -21 & 19 & -29 & 3 & 2 & s\\
5107.447 & \ion{Fe}{1} & 1.000 & 14 & 9 & 13 & -23 & 11 & -31 & 0 & 2 & s\\
5110.413 & \ion{Fe}{1} & 1.570 & 19 & 7 & 21 & -28 & 19 & -33 & 2 & 2 & s\\
5150.839 & \ion{Fe}{1} & 1.500 & 38 & 21 & 29 & -22 & 26 & -25 & 3 & 2 & s\\
5194.941 & \ion{Fe}{1} & 1.090 & 29 & 11 & 20 & -24 & 19 & -29 & 3 & 2 & s\\
5227.189 & \ion{Fe}{1} & 1.000 & 0 & 3 & -4 & -31 & -2 & -32 & 0 & 1 & s\\
5247.050 & \ion{Fe}{1} & 1.990 & 51 & 30 & 36 & -18 & 34 & -20 & 5 & 1 & s\\
5250.209 & \ion{Fe}{1} & 3.000 & 121 & 44 & 95 & 3 & 89 & 4 & 6 & 0 & s\\
5269.537 & \ion{Fe}{1} & 1.200 & -13 & 1 & -11 & -31 & -11 & -32 & 0 & 0 & s\\
5348.314 & \ion{Cr}{1} & 1.590 & 48 & -2 & 35 & -29 & 32 & -32 & 2 & 1 & s\\
5371.489 & \ion{Fe}{1} & 1.000 & -8 & -13 & -2 & -35 & 0 & -38 & 0 & 0 & s\\
5379.573 & \ion{Fe}{1} & 1.100 & 36 & 30 & 14 & -5 & 9 & -9 & 3 & 1 & s\\
5381.022 & \ion{Ti}{2} & 0.920 & 13 & 37 & 0 & 10 & -3 & 4 & 2 & 0 & s\\
5394.670 & \ion{Mn}{1} & 1.860 & 55 & -35 & 49 & -34 & 43 & -33 & 3 & 1 & s\\
5397.127 & \ion{Fe}{1} & 1.430 & 10 & -11 & 15 & -31 & 14 & -34 & 0 & 2 & s\\
5405.774 & \ion{Fe}{1} & 0.750 & 6 & -15 & 3 & -31 & 2 & -34 & 0 & 2 & s\\
5429.696 & \ion{Fe}{1} & 1.380 & 8 & -14 & 10 & -32 & 9 & -37 & 0 & 1 & s\\
5432.539 & \ion{Mn}{1} & 2.140 & 94 & -27 & 64 & -24 & 56 & -25 & 4 & 1 & s\\
5434.523 & \ion{Fe}{1} & -0.010 & 8 & -18 & 3 & -32 & 3 & -35 & 0 & 2 & \\
5436.295 & \ion{Fe}{1} & 1.290 & 41 & 23 & 14 & 4 & 10 & 1 & 2 & 0 & s\\
5436.588 & \ion{Fe}{1} & 1.820 & 125 & 0 & 62 & 2 & 71 & -1 & 4 & 1 & s\\
5497.516 & \ion{Fe}{1} & 2.260 & 66 & -4 & 59 & -29 & 56 & -33 & 4 & 1 & s\\
5501.465 & \ion{Fe}{1} & 1.880 & 51 & 5 & 46 & -19 & 41 & -26 & 3 & 1 & s\\
5506.778 & \ion{Fe}{1} & 2.000 & 44 & 5 & 49 & -27 & 45 & -30 & 2 & 1 & s\\
5707.049 & \ion{Fe}{1} & 1.370 & 20 & 0 & 7 & -23 & 9 & -3 & 1 & 2 & s\\
6013.510 & \ion{Mn}{1} & 1.720 & 61 & 1 & 36 & -5 & 32 & -7 & 3 & 1 & s\\
6093.642 & \ion{Fe}{1} & 0.770 & 60 & 20 & 4 & -1 & 0 & -3 & 3 & 0 & s\\
6094.372 & \ion{Fe}{1} & 0.670 & -17 & 5 & -17 & -1 & -16 & -3 & 0 & 0 & s\\
6149.246 & \ion{Fe}{2} & 1.350 & 26 & 32 & 41 & 19 & 63 & 17 & 6 & 1 & s\\
6191.557 & \ion{Fe}{1} & 0.910 & 54 & 15 & 14 & -13 & 15 & -18 & 3 & 2 & s\\
6200.312 & \ion{Fe}{1} & 1.510 & 129 & 30 & 50 & -3 & 44 & -6 & 5 & 1 & s\\
6213.429 & \ion{Fe}{1} & 2.000 & 218 & 0 & 82 & 0 & 73 & -32 & 4 & 1 & s\\
6215.143 & \ion{Fe}{1} & 0.850 & 117 & -8 & 16 & -5 & 10 & -9 & 3 & 1 & s\\
6219.280 & \ion{Fe}{1} & 1.660 & 96 & 52 & 42 & -14 & 38 & -18 & 5 & 1 & s\\
6226.734 & \ion{Fe}{1} & 1.350 & 233 & 0 & 20 & 1 & 16 & -1 & 3 & 0 & s\\
6230.722 & \ion{Fe}{1} & 1.240 & 55 & 17 & 25 & -17 & 22 & -20 & 4 & 2 & s\\
6232.640 & \ion{Fe}{1} & 1.990 & 205 & 0 & 78 & 14 & 68 & 9 & 5 & 0 & s\\
6237.319 & \ion{Si}{1} & 0.970 & -23 & 10 & 0 & 13 & 0 & 10 & 1 & 0 & s\\
6238.386 & \ion{Fe}{2} & 1.460 & -16 & 26 & 34 & 22 & 33 & 17 & 4 & 2 & s\\
6246.318 & \ion{Fe}{1} & 1.580 & 112 & 74 & 38 & 6 & 34 & 1 & 5 & 1 & s\\
6252.555 & \ion{Fe}{1} & 0.950 & 47 & 18 & 20 & -13 & 17 & -18 & 3 & 2 & s\\
6258.102 & \ion{Ti}{1} & 1.010 & 68 & -35 & 25 & -25 & 20 & -25 & 3 & 1 & s\\
6258.707 & \ion{Ti}{1} & 1.110 & 86 & -31 & 17 & -25 & 13 & -25 & 3 & 2 & s\\
6261.099 & \ion{Ti}{1} & 0.830 & 70 & -40 & 18 & -28 & 14 & -28 & 3 & 1 & s\\
6302.493 & \ion{Fe}{1} & 2.490 & 457 & 90 & 100 & 28 & 97 & 21 & 8 & 0 & s\\
6303.757 & \ion{Ti}{1} & 0.920 & 168 & -42 & 72 & -17 & 61 & -14 & 4 & 0 & \\
6393.600 & \ion{Fe}{1} & 0.910 & 27 & 5 & 10 & -15 & 10 & -21 & 1 & 2 & s\\
6430.845 & \ion{Fe}{1} & 1.240 & 80 & 16 & 33 & -11 & 30 & -16 & 4 & 1 & s\\
\hline 
\enddata
\end{deluxetable*}
\clearpage

\section{The Candidate Zeeman-Sensitive Lines} \label{sec:result}  

In Section~\ref{sec:methodology}, we develop a methodology to automatically determine a $Z$- and $T$-index, allowing empirical quantification of both the magnetic and temperature sensitivity of individual lines. In addition to the literature magnetic lines, other solar spectral spectral lines are also influenced by magnetic activity. We therefore apply the methodology described in Section~\ref{sec:methodology} to evaluate the $Z$- and $T$-index for all available atomic lines in our observed spectra.

    \subsection{Line selection procedure} 
    \label{ssec:can_line} 

\begin{figure}[h!]
    \centering
        \includegraphics{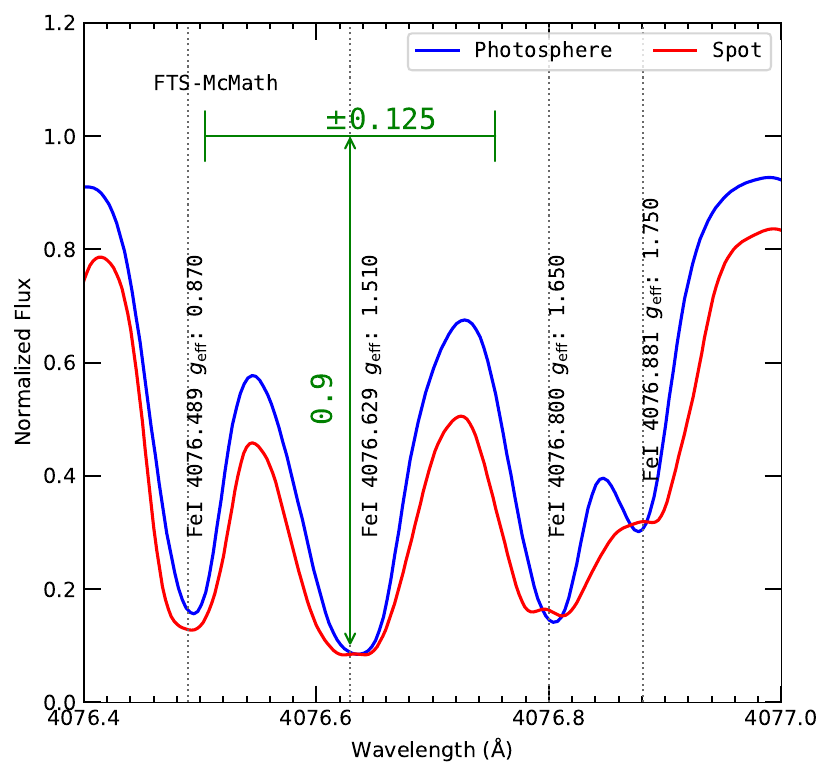}
        \caption{An example of rejected lines from FTS McMath data that are outside of our acceptable criteria labeled in green. Lines are rejected on the basis of being blended due to their separation being too small  ($<$ 0.25\;\AA) as well as being too strong (greater than 0.90). This set of lines is notable for the left-to-right increase in $g_{\rm eff}$ and also visible line splitting. The \ion{Fe}{1} 4076.629\;\AA\ and 4076.800\;\AA\ lines with $g_{\rm eff}$ of 1.510 and 1.650 clearly show the increasing effect of Zeeman-splitting with $g_{\rm eff}$.}
        \label{fig:lin_reject}
    \end{figure}

    We construct a clean, well-defined list of spectral lines that can be used to study their response to magnetic activity. We focus on the 3950–6670\;\AA\ region, which is covered by both the EXOhSPEC and FTS McMath data and is relatively free of strong telluric contamination. Using the wavelength-corrected observation spectra and experience gained from our analysis of the literature magnetic lines in Section~\ref{sec:methodology}, we adopt the following selection criteria for absorption lines in terms of the photosphere data as (1) the line-center depth relative to the normalized continuum must be at least 0.10, excluding weak features, (2) the line depth should not be greater than 0.90 to remove very strong lines that could be saturated, (3) should be separated by more than 25 sampling points from neighborhood lines which is equivalent to 0.05 to 0.17\;\AA\ in FTS McMath data (see next paragraph for more detail on blended lines), (4) feature must also satisfy a local-prominence threshold of 10\%, measured relative to the surrounding local baseline. Unlike criterion (1), this criterion tests whether the absorption minimum is sufficiently distinct from neighboring absorption. A feature can therefore satisfy the continuum-depth requirement but fail the local-prominence requirement. For example, in Figure~\ref{fig:lin_reject}, the \ion{Fe}{1} 4076.881\;\AA\ line illustrates the $>$ 10\% threshold in the photosphere, but in the umbral spectra its threshold becomes lower than 10\%, and (5) the lines should be detectable in both photosphere and spot data. Figure~\ref{fig:lin_reject} illustrate the rejected line from our selection criteria due to the separation and saturation of the line.

    We have one further line selection criterion to account for spectral blending, as nearby absorption features likely do contribute to our spectra. Using the FTS McMath photospheric spectrum, we estimate the blending fraction and assign a blending flag to each detected line in order to identify significantly blended lines. We adopted the line spacing between adjacent lines calculated from the wavelength at the center of the line $\Delta \lambda_{ab} = |\lambda_{a} - \lambda_{b}|$ (hereafter the line spacing) and the average width of two adjacent lines $W_{ab} = (W_{a} + W_{b})/2 $ (hereafter the average width) to calculate the possibility of the line being blended and to define a suitable blending warning flag. If the average width is larger than 50\% compared to the line spacing, the line is flagged with a ``b'' warning to indicate possible line blending. If the percentage becomes larger than 100\%, indicating severe blending, the line is removed from the line list. Nevertheless, as the fitting process was carried out with the defined spectrum region, there is possibility that a neighborhood line with the region of interest, which is not blended with the selected lines, affects the continuum fitting region.

    \subsection{Line identification} 
    \label{ssec:lineid} 
    Following line selection process above, we retrieve the atomic parameters for the selected spectral lines by using a list of the most probable atomic solar absorption lines generated from the VALD3 stellar spectrum\footnote{http://vald.astro.uu.se/} \citep{1995A&AS..112..525P,2000BaltA...9..590K,2015PhyS...90e4005R} by adopting the solar parameter of $T_{\rm eff}$ = 5777 K, $\log g$ = 4.437, $v_{\rm micro}$ = 2.0 km/s, and the metallicity of [m/H] = 0.0. Detected lines are identified based on the difference between the detected wavelength of the absorption line from observation ($\lambda_{obs,i}$) and the wavelength from the VALD database ($\lambda_{\rm VALD}$). For each detected absorption line, the top five VALD lines with minimum $\Delta \lambda=| \lambda_{obs,i} - \lambda_{\rm VALD}| < 0.05\;\rm\AA$ would then be selected and then reordered by the strength of the line. Finally, the atomic parameters of the VALD strongest absorption line are selected for line identification.

    In the solar spectrum, especially in spot data, molecular lines are readily visible in regions beyond 4880\;\AA. This is to be expected since dark umbral regions are well known to provide lower temperatures than the photosphere as a whole. These molecular lines provide complication to the analysis; therefore, to ensure that the molecular lines were removed from the list of selected lines, we adopted the position of the molecular lines from the table of ``The solar spectrum 2935\;\AA\ to 8770\;\AA" \citep{1966sst..book.....M}. The selected spectral lines located within $\pm$0.075\;\AA\ of a position of any molecular line are excluded from the list of selected lines.  This process provides 3796 spectral lines for both the photosphere and spot datasets and defines this final line list as the candidate line list (a sample of line list displayed in Table~\ref{tab:candidatelines}).
    
    We take into account that this process could induce the faulty identifications of absorption lines due to the uncertainty of the wavelength solution and by disturbance. Therefore, we compared our identified lines with the wavelength of the solar absorption lines of \cite{1998A&AS..131..431A} (hereafter A98) and \cite{2011A&A...525A..74M, 2012A&A...544A.125M, 2013A&A...560A..61M}(hereafter M123). Of the 3796 lines detected, in similar coverage of A98 and M123, we found that 2911 of the lines were matched, while the remaining 885 do not match our line list due to the different line selection criteria, local wavelength distortions as well as a contamination of molecular lines. In some regions this will likely be due to the variation of wavelength calibration in the FTS McMath data, which could be the systematic error described by \cite{2016A&A...587A..65R}. Moreover, the update of the line list in the VALD database since the spectral atlases were published could result in unmatched identification. In Table~\ref{tab:candidatelines}, the last three columns of the Table contain flags ``s" for the detection of the Stokes $V$ feature, ``b" for blending warning, and ``c" for candidate lines that line identification are consistent with A98 or M123, respectively.

    \subsection{Candidate lines measurement} 
    \label{ssec:can_measurement} 
    
    Following the methodology described in Section~\ref{sec:methodology}, the candidate lines obtained from Section~\ref{ssec:can_line} were measured for $\rm FWHM$ and $\rm cFlux$. The corresponding $\Delta FWHM$ and $\Delta cFlux$ were then calculated and evaluated using the same algorithm described in Section~\ref{ssec:criteria} to derive the $Z$- and $T$-indices. From selected lines, we were able to evaluate $Z$- and $T$-index for the 2617 lines, which 2102 lines have $Z$-index $\geq$ 1, where Table~\ref{tab:candidatelines} shows the sample of the final list of magnetically sensitive lines obtained from the Zeeman-sensitivity analysis that is evaluated to have high Zeeman-sensitivity (Z $\geq$ 6). The full version of Table~\ref{tab:candidatelines} is published in the electronic version.
    
\begin{figure*}
    \centering
    \includegraphics[width=0.85\textwidth]{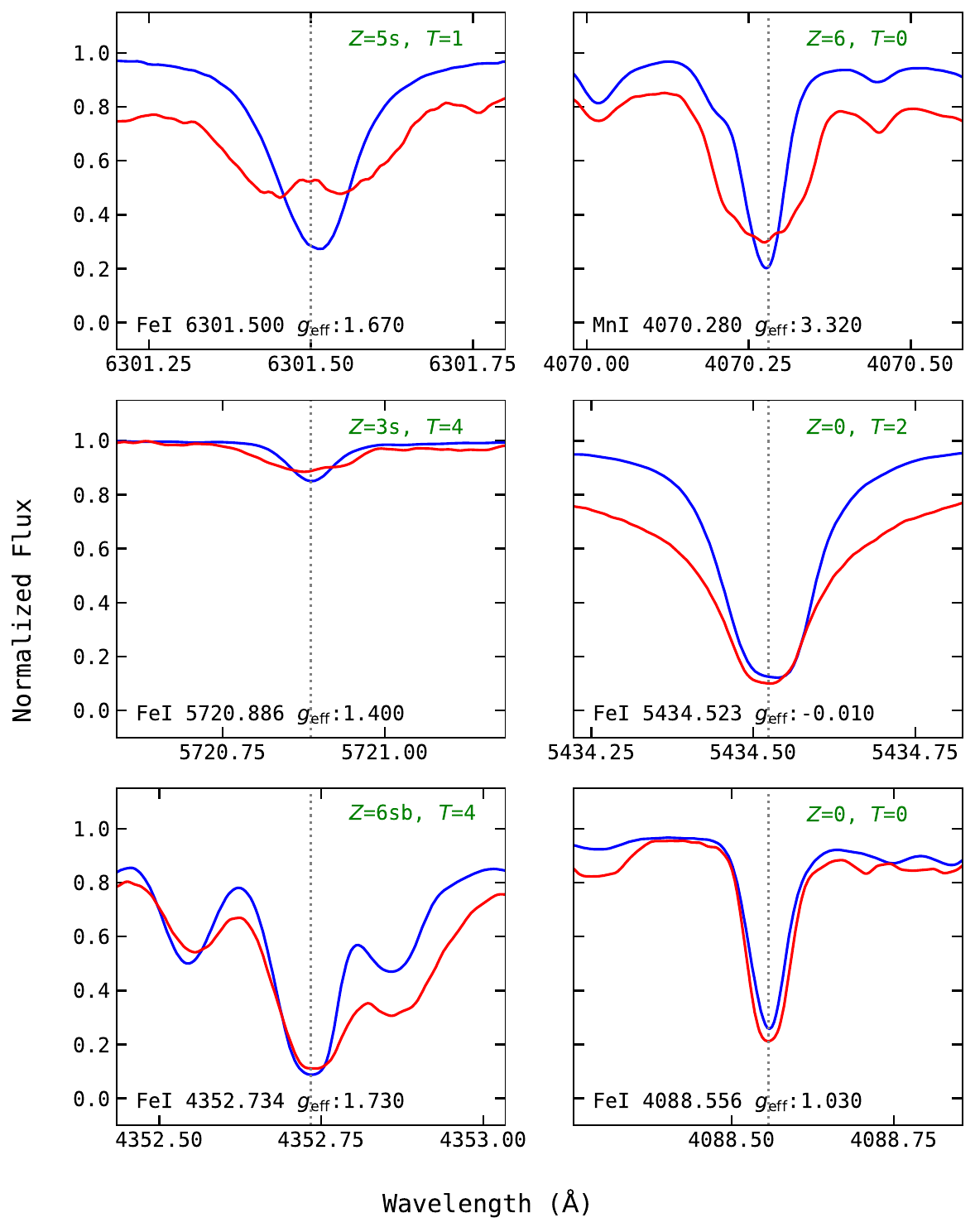}
    \caption{
    Examples of candidate lines with different $Z$- and $T$-indices. Each panel compares the normalized FTS McMath photospheric spectrum in blue with the spot spectrum in red. The line identification, effective Landé factor and catalogue indices are indicated. The top panels show examples with $Z>T$, the middle panels show examples with $T>Z$, and the bottom panels illustrate different blending conditions. The relative index values do not establish the dominant physical mechanism responsible for the observed profile changes.    
    \label{fig:zeeman_candidate}}
    \end{figure*}

    In Figure~\ref{fig:zeeman_candidate}, we show examples that highlight the different sensitivity indices of our candidate magnetically sensitive lines. The \ion{Fe}{1} 6301.500\;\AA, with $g_{\rm eff}$ of 1.670 plotted on the left top panel is a highly sensitive line that clearly displays split lines with a high $Z$-index of 5 and a $T$ -index of 1. This line demonstrates a line with a dominant response to the magnetic field. However, in the right top panel \ion{Mn}{1} 4070.280\;\AA, is classified with $Z$-index of 6 and $T$-index of 0 but absent in the Stokes $V$ feature as a $V/I_{c}$ amplitude below our detection threshold. The result suggests that under appropriate conditions the $Z$-index method can be more sensitive than Stokes $V$.

    The middle panels of Figure~\ref{fig:zeeman_candidate} show a sample of candidate lines when the $T$-index exceeds the $Z$-index, indicating that temperature effects dominate over magnetic contributions. The \ion{Fe}{1} 5720.886\;\AA\, with a $Z$-index of 3 and a $T$-index of 4, still exhibits a detectable Stokes $V$ feature (``s" flag), suggesting that  its variability is influenced by both magnetic and temperature effects. In contrast, the \ion{Fe}{1} 5434.523\;\AA\ line, with a $Z$-index of 0 and a $T$-index of 2, is likely dominated by temperature-related variations with little or no magnetic contribution. These lines therefore illustrate different relative contributions of temperature and magnetic effects, which is consistent with their lower $g_{\rm eff}$ values and the presence or absence of detectable Stokes $V$ features but we stress that the indices do not establish relative physical contributions to the observed line variability between photosphere and spot.


\begin{deluxetable*}{clc|rr|rr|rr|cc|ccc}
\tablecaption{
The sample of magnetically sensitive candidate line with highly Zeeman-sensitivity index (with $Z\geq$ 6) in the solar spectrum with our measured methodology. The $Z$-index and $T$-index obtained from the measurement of the photosphere and sunspot data is the same as Table~\ref{tab:lit_measure}. The columns with letters indicate the line properties. The flag ``s": indicates a detectable of Stokes $V$ feature, ``b": indicate the line is partially blend with neighborhood line, and ``c": line has a cross-validated identification with A98 or M123.
\label{tab:candidatelines}}
\tabletypesize{\scriptsize}
\tablehead{
\multicolumn{3}{c}{}   &
\multicolumn{2}{c}{FTS McMath} & 
\multicolumn{2}{c}{EXOhS05} & 
\multicolumn{2}{c}{EXOhS25} &
\multicolumn{2}{c}{}&
\multicolumn{3}{c}{flags}\\    
\cline{12-14}
\colhead{$\lambda$ (\AA)}&\colhead{Elem}&\colhead{$g_{\rm eff}$}& 
\colhead{$\Delta FWHM$}&\colhead{$\Delta cFlux$} &
\colhead{$\Delta FWHM$} &\colhead{$\Delta cFlux$} &
\colhead{$\Delta FWHM$} &\colhead{$\Delta cFlux$}&
\colhead{$Z$-index}&\colhead{$T$-index}&
\colhead{Stokes}&\colhead{Blend}&\colhead{Id}
}
\startdata
6302.493 & \ion{Fe}{1} & 2.490 & 457 &  90 & 100 &  28 &  97 &  21 & 8 & 0 & s & o & c \\
4438.342 & \ion{Fe}{1} & 2.490 & 129 &  56 &  71 &  14 &  59 &  10 & 7 & 0 & s & o & c \\
4704.948 & \ion{Fe}{1} & 2.490 & 083 &  64 &  51 &  14 &  46 &  10 & 7 & 0 & s & o & c \\
6020.168 & \ion{Fe}{1} & 1.430 & 208 &  55 &  94 &  10 & 115 &  03 & 7 & 1 & s & b & c \\
4070.280 & \ion{Mn}{1} & 3.320 &  73 &  48 &  39 &  16 &  36 &  10 & 6 & 0 & - & o & c \\
4340.128 & \ion{Cr}{1} & 1.370 & 149 &  29 & -74 &  49 & -76 &  76 & 6 & 2 & - & b & - \\
4352.734 & \ion{Fe}{1} & 1.730 & 142 &  27 & 100 & -19 &  94 & -21 & 6 & 4 & s & b & c \\
4440.479 & \ion{Fe}{1} & 1.790 & 304 &  28 &  84 &   1 &  76 &   1 & 6 & 2 & s & o & c \\
4480.137 & \ion{Fe}{1} & 1.170 &  66 &  34 &  50 & -17 &  45 & -20 & 6 & 0 & s & o & c \\
4522.628 & \ion{Fe}{2} & 0.920 &  19 & 104 & 160 &  15 & 163 &   7 & 6 & 0 & s & b & c \\
4529.480 & \ion{Ti}{2} & 1.010 & 146 &  41 &  74 &   7 &  63 &   0 & 6 & 4 & s & b & c \\
4554.989 & \ion{Cr}{2} & 1.330 & 055 &  35 &  32 &  12 &  29 &  11 & 6 & 0 & s & b & c \\
4582.830 & \ion{Fe}{2} & 1.630 &  41 &  89 &  23 &  28 &  21 &  23 & 6 & 2 & s & o & c \\
4669.171 & \ion{Fe}{1} & 1.920 & 274 &  76 &  58 &   7 &  58 &   2 & 6 & 0 & s & o & c \\
4722.153 & \ion{Zn}{1} & 1.750 &  67 & 105 &  30 &  22 &  26 &  17 & 6 & 0 & s & o & c \\
4864.329 & \ion{Cr}{2} & 1.030 & 119 &  48 &  39 &  15 &  32 &  14 & 6 & 2 & s & o & c \\
4881.717 & \ion{Fe}{1} & 0.850 & 352 &  28 & 237 & -14 & 217 & -17 & 6 & 0 & s & b & c \\
5198.711 & \ion{Fe}{1} & 1.500 &  78 &  33 &  52 & -14 &  45 & -19 & 6 & 2 & s & o & c \\
5225.526 & \ion{Fe}{1} & 2.250 & 113 &  62 &  94 & -15 &  85 & -16 & 6 & 1 & s & o & c \\
5237.322 & \ion{Cr}{2} & 1.340 & 053 &  46 &  37 &  18 &  26 &  16 & 6 & 1 & s & o & c \\
5250.209 & \ion{Fe}{1} & 3.000 & 121 &  44 &  95 &   3 &  89 &   4 & 6 & 0 & s & o & c \\
5275.747 & \ion{Cr}{1} & 2.170 &  77 &  31 &  61 &  -3 &  55 &  -4 & 6 & 1 & s & b & c \\
5391.459 & \ion{Fe}{1} & 1.410 &  74 &  51 &  89 &   7 &  46 &   2 & 6 & 1 & s & o & c \\
5425.249 & \ion{Fe}{2} & 1.240 &  69 &  30 &  44 &  19 &  38 &  14 & 6 & 1 & s & o & c \\
5481.243 & \ion{Fe}{1} & 1.420 & 373 &  28 & 269 &   3 & 284 & -02 & 6 & 0 & s & b & c \\
5483.098 & \ion{Fe}{1} & 1.860 &  57 &  34 &  32 &  12 &  32 &   6 & 6 & 0 & s & o & c \\
5543.935 & \ion{Fe}{1} & 1.610 &  62 &  50 &  34 &  12 &  30 &   3 & 6 & 0 & s & o & c \\
5562.705 & \ion{Fe}{1} & 1.540 &  63 &  48 &  34 &  11 &  29 &   5 & 6 & 1 & s & o & c \\
5641.001 & \ion{Sc}{2} & 1.500 &  93 &  28 &  38 &  17 &  34 &  13 & 6 & 0 & s & o & c \\
5657.896 & \ion{Sc}{2} & 1.490 &  51 &  62 &  26 &  24 &  21 &  20 & 6 & 0 & s & o & c \\
5669.042 & \ion{Sc}{2} & 1.490 &  63 &  25 &  19 &  14 &  16 &  11 & 6 & 0 & s & o & c \\
5712.131 & \ion{Fe}{1} & 2.010 &  71 &  38 &  52 &   3 &  44 &   1 & 6 & 0 & s & o & c \\
5775.080 & \ion{Fe}{1} & 1.420 &  62 &  45 &  34 &  11 &  32 &   5 & 6 & 0 & s & o & c \\
6149.246 & \ion{Fe}{2} & 1.350 &  26 &  32 &  41 &  19 &  63 &  17 & 6 & 1 & s & o & c \\
6151.617 & \ion{Fe}{1} & 1.840 & 468 &  48 &  75 &   5 & 269 &   2 & 6 & 0 & s & o & c \\
6456.380 & \ion{Fe}{2} & 1.180 & 138 &  71 &  16 &  20 &  12 &  13 & 6 & 1 & s & o & c \\
6475.624 & \ion{Fe}{1} & 1.900 & 407 &  30 & 103 &   1 &  99 &  -1 & 6 & 0 & s & o & c \\
6481.869 & \ion{Fe}{1} & 1.500 & 192 &  38 &  58 &   3 &  51 &   0 & 6 & 1 & s & o & c \\
6663.441 & \ion{Fe}{1} & 1.500 & 188 &  45 &  78 &   1 &  59 &  -2 & 6 & 0 & s & o & c \\
\enddata
\tablecomments{Table~\ref{tab:candidatelines} is published in its entirety in machine-readable format. A portion showing high $Z$-index is shown here for guidance regarding its form and content.}
\end{deluxetable*}

\section{Summary and Discussion}
\label{sec:discussion}

We constructed a new magnetically sensitive candidate line list by using the literature magnetic lines as a reference to develop a methodology to expand the documented line list by more than an order of magnitude. From the list of selected solar absorption lines analyzed for Zeeman-sensitivity analysis, we identified 1542 lines with $Z$-index $\geq$ 1 and $Z$-index $>$ $T$-index, of which 39 lines are evaluated to have high magnetic sensitivity with $Z$-index $\geq$ 6 (see Table~\ref{tab:candidatelines}). This line-by-line approach enables a systematic evaluation of the sensitivity of magnetic and temperature-related effects of individual spectral lines. 

However, we caution that our index evaluation methodology is a simplistic quantification of the line profile and does not fully account for the variety of different line shapes that we encounter. For example, in the plot of the top panels of Figure~\ref{fig:zeeman_candidate} we contrast the low $T$-index lines, the high $Z$-index \ion{Fe}{1} 6301.500\;\AA\ and \ion{Mn}{1} 4070.280\;\AA\ line profiles. The core of the line present as magnetic line splitting or broadening, respectively, alongside notably different line wings, and we note that there can be an absence of a clear Stokes $V$ signal (``s" flag) even for high $Z$-index lines as \ion{Mn}{1} 4070.280\;\AA\ line exhibit. Similarly, line broadening differences are also prevalent in high $T$-index lines. For example, in Figure~\ref{fig:zeeman_candidate} the line \ion{Fe}{1} 5434.523\;\AA\ line has very broad wings, while the wings of the line \ion{Fe}{1} 4088.556\;\AA\ line remain relatively triangular.

The $Z$-index should be interpreted as an empirical measure combining the magnitude and repeatability of the observed spot-to-photosphere profile change resembling the Zeeman broadening effect, rather than as a direct measurement of intrinsic magnetic sensitivity or as a formal statistical significance. The FTS McMath data provide the highest-resolution measurement, while the EXOhSPEC observations test whether a related response remains detectable at lower resolution and under different spot-sampling conditions. The $T$-index provides a model-dependent warning of temperature-related profile changes within the adopted synthetic comparisons. Applying the empirical criteria $Z\geq 1$ and $Z>T$, we select 1542 candidate lines. These criteria identify lines for further investigation; they do not quantitatively separate magnetic and thermal contributions or establish the dominant physical mechanism.

An even more ubiquitous problem than different line geometries is the presence of blending. Our methodology was composed based on the use of literature magnetic lines, for which only 4 out of 82 lines were removed due to blending. However, the literature lines already represent a carefully chosen subset, which disguises the extent of the problem. For simplicity, the same blending criterion was applied uniformly across the wavelength range, although blending is substantially more prevalent at bluer wavelengths. Although an additional symmetry criterion could potentially improve line identification, we find that the blending flag serves as a suitable warning flag. This effect is illustrated in the bottom panels of Figure~\ref{fig:zeeman_candidate}, which display examples of \ion{Fe}{1} lines blending in the red wing of their line profile. The \ion{Fe}{1} 4352.734\;\AA\ line, with a $Z$-index of 6 with a $T$-index of 4, is seriously affected by the blending in its red wing from a nearby strong absorption line. This can be contrasted with the \ion{Fe}{1} 4088.556\;\AA\ line, where a $Z$-index = 0, $T$-index = 0, with minor variations in the surrounding lines but little change in the line itself. Although this line also blends in its red wing from a feature at 4088.749\;\AA, the contribution of this is far below the 50\% threshold required to trigger the blending flag. Despite these limitations, the resulting candidate line list provides a robust basis for investigating magnetically sensitive spectral diagnostics in Sun-like stars.

Future improvements in spectral databases with variety of multi-epoch observation is expected to enhance the completeness and reliability of activity-sensitive line diagnostics. To illuminate the physical complexity of the solar line profiles due to sunspots, we note that spatially resolved, time-resolved, simultaneous, multi-wavelength imaging and spectroscopy are desirable. For example, optical spectroscopy, the Paranal solar ESPRESSO Telescope:PoET \citep{2025arXiv250508540S}, which aims to monitor the integrated Sun disk and resolved disk simultaneously, allows astronomers to understand the variability in solar-type stars. In UV spectroscopy, \cite{2024NatAs.tmp..255L} used the Interface Region Imaging Spectrograph (IRIS) to illustrate the super-Alfvénic slippage of reconnecting magnetic field lines and suggests future potential to test 3D MHD models of magnetic regions with multiplexed high-resolution UV spectroscopy with future missions such as MUSE.

\begin{acknowledgments}
This work has made use of the VALD database, operated at Uppsala University, the Institute of Astronomy RAS in Moscow, and the University of Vienna. NSO/Kitt Peak FTS McMath data used here were produced by NSF/NOAO. The production of these data is done within the frame of ESA PECS project No. C98081 (2009-2012) ``Production and cross-calibration of space-borne sunspot data".

The authors thank the anonymous referee for insightful and constructive comments, which significantly improved the clarity and strength of this paper. This work is supported by the Fundamental Fund of Thailand Science Research and Innovation (TSRI) through the National Astronomical Research Institute of Thailand (Public Organization) (FFB700062/0269) and in part by grants from the UK STFC  ST/P005667/1, ST/R006598/1, ST/T007311/1, ST/W508020/1. This work has been done using the facilities of Chalawan High-Performance Computing (https://chalawan.narit.or.th) at the National Astronomical Research Institute of Thailand (NARIT).
\end{acknowledgments}





%
\facilities{McMath-Pierce}

\bibliography{ref}{}
\bibliographystyle{aasjournalv7}



\end{document}